\documentclass[11pt,a4paper]{article}

\usepackage[utf8]{inputenc}
\usepackage[T1]{fontenc}
\usepackage{lmodern}
\usepackage[a4paper,margin=2.5cm]{geometry}
\usepackage{microtype}
\usepackage{amsmath}
\usepackage{graphicx}
\usepackage{booktabs}
\usepackage[font=small,labelfont=bf]{caption}
\usepackage[round,authoryear]{natbib}
\usepackage[hidelinks]{hyperref}
\usepackage{xurl}

\graphicspath{{figures/}}

\newcommand{\dT}{\Delta T}
\newcommand{\degC}{\,\textdegree{}C}

\title{Where Hungary's land surface warmed most, few people live:\\
Landsat summer surface warming 2004--2026 crossed with census blocks}
\author{Milan Janosov\\[2pt]
\small Geospatial Data Consulting, Budapest, Hungary}
\date{}

\begin{document}
\maketitle

\begin{abstract}
\noindent
Maps of land-surface temperature (LST) change are often used to communicate the warming of various areas,
from agricultural fields to urban spaces. In this study, we use LST to approximate the extent of surface
warming experienced by the local population. To achieve this, we difference summer-median Landsat 5--9 LST
composites (2004--2008 and 2022--2026, 30\,m) over Hungary and assign each of the 9.6 million residents
of the 194,382 blocks of the 2022 census the change at their block centroid. Since sensor changes and
clear-sky sampling make absolute differences unreliable, we foreground rank-based statistics. Our
findings show that the fastest-warming
10\% of the national area holds 0.7\% of residents, the fastest-warming quarter 4.0\%, and the
faster-warming half 23.8\% (23.2\% of residents aged 65+). Within each of the ten largest cities, the city's own
fastest-warming quarter by area holds 1--18\% of residents instead of 25\%, and the share of residents
aged 65+ is lower still in every city. The 131 most extreme warming patches in these cities are
mostly peripheral industrial sites and arable land, with 13--23 thousand residents within
500\,m of them. Within the same ${\sim}1$\,km$^2$ block, mature tree canopy is about 2\degC{}
cooler at the surface than built-up land. A change map is not a targeting map; we outline what an
exposure layer would require.
\end{abstract}


\section{Introduction}

Satellite thermal-infrared observations have made land-surface temperature (LST) the most widely
available spatial proxy for urban and regional heat \citep{voogt2003,zhou2019}. Surface urban heat
islands have been quantified for hundreds of cities worldwide \citep{peng2012}
and for European cities in particular \citep{schwarz2011}, and their magnitude is known to depend on
biome, vegetation state and the definition of the urban reference area \citep{imhoff2010,chakraborty2019simplified}.
LST is not air temperature: it measures radiative skin temperature of roofs, pavement, soil and canopy,
and its relationship to the air temperature experienced by people varies with surface type and time of
day \citep{voogt2003,stewart2012,venter2021}. For Hungarian and Central European cities, a surface
urban-heat-island record based on satellite thermal imagery goes back two decades
\citep{pongracz2006,pongracz2010}.

A second strand of work asks who is exposed. In cities in the US and worldwide, summer daytime surface heat is
systematically higher in neighbourhoods with lower income and larger shares of people of colour
\citep{chakraborty2019erl,hsu2021,benz2021}. These studies combine a \emph{present-day} heat
layer with population, and globally, population-weighted exposure to extreme urban heat has grown much
faster than a land-area view would suggest \citep{tuholske2021}. Heat-related health risk is concentrated among older people \citep{kovats2008},
and the summer of 2022 alone was associated with tens of thousands of heat-related deaths in Europe
\citep{ballester2023}.

Long-term \emph{change} maps are a different object. They are attractive for communication because
they show where conditions worsened, and the multi-decadal Landsat archive \citep{crawford2023} makes them
straightforward to produce at 30\,m. But a change map answers ``where did the surface warm most?'',
not ``where are many people living on hot surfaces today?''. Here we quantify the gap between the two for an
entire country. We cross a national 30\,m Landsat summer LST difference map for Hungary with the 2022
census at block level, report how residents and residents aged 65+ are distributed over the warming
distribution nationally and within cities, characterise the most extreme warming patches, and measure
the within-block surface temperature contrast between mature canopy and built-up land. Throughout,
we emphasise statistics that use only the \emph{ranking} of the warming field, because the absolute
degree values of a two-epoch Landsat difference are not reliable to better than a few degrees
(Section~\ref{sec:limits}).

\section{Data}
\label{sec:data}

\paragraph{Landsat surface temperature.} We use the Landsat Collection~2 Level-2 surface temperature
product \citep{crawford2023,usgs_c2l2}, Tier~1 scenes only, from Landsat~5 TM and Landsat~7 ETM+ (band
ST\_B6) in the baseline epoch 2004--2008 and Landsat~8 and~9 TIRS (ST\_B10) in the recent epoch 2022--2026.
The product's single-channel algorithm and its validation are described by \citet{cook2014} and
\citet{malakar2018}; comparable open implementations exist \citep{ermida2020}. Scene inventories were
queried from the USGS LandsatLook STAC service and pixels read from Microsoft Planetary Computer
\citep{planetarycomputer2022}. The native resolution of the thermal bands is 120\,m (TM), 60\,m (ETM+)
and 100\,m (TIRS), distributed resampled to the 30\,m grid. All ETM+ scenes in the baseline are
SLC-off: after 2003, wedge-shaped gaps remove about 22\% of each ETM+ scene, which the per-pixel median
compositing treats as missing data (Section~\ref{sec:limits}). The mid-morning overpass time also
differs between the epochs by tens of minutes.

\paragraph{Census population.} The Hungarian Central Statistical Office (KSH) provided the 2022 census
population at census-block level \citep{ksh2022}: 194,382 blocks with centroid coordinates in the
Hungarian national grid (EOV, EPSG:23700), 9,603,634 residents, and counts in three age groups
(0--14, 15--64, 65+; 1,979,443 residents, 20.6\%, are aged 65+). Block-level data are not redistributable;
only district- and city-level aggregates are published.

\paragraph{Land cover and optical imagery.} Tree and built-up cover come from ESA WorldCover 2021 v200
at 10\,m \citep{zanaga2022} (classes 10 ``tree cover'' and 50 ``built-up''). Sentinel-2 Level-2A imagery
\citep{drusch2012}, 2017--2026, was used to check the most extreme warming patches.

\paragraph{Boundaries.} County, district (\emph{járás}) and city boundaries are OpenStreetMap
administrative polygons \citep{osm}. The national reference area is the union of the 19 counties and
Budapest. Districts number 174; Budapest, which is not part of the \emph{j\'ar\'as} system, is treated as one
additional unit.

\section{Methods}
\label{sec:methods}

\subsection{Summer LST composites and the difference map}
\label{sec:composites}

Processing was run separately for each of the 20 county units (19 counties and Budapest), each on its
county bounding box padded by 2\,km, all on one shared national 30\,m EOV lattice. For every Tier~1
scene acquired between 15~June and 15~August of each year, the surface temperature band was scaled
to kelvin and converted to \textdegree{}C; pixels were masked if the QA\_PIXEL flags indicated fill,
dilated cloud, cirrus, cloud, cloud shadow or snow \citep[CFMask;][]{zhu2012,foga2017}, if QA\_RADSAT flagged
saturation, if the ST\_QA uncertainty exceeded 4\,K, or if they lay within 1\,km of a cloud object larger
than 5 pixels (smaller cloud objects are treated as false positives). Each masked scene was reprojected
once, bilinearly, to the 30\,m grid.

Scenes from the same date and WRS path were combined into one observation. An observation was rejected
if its median LST over the unit fell outside $-10$ to $60$\degC{} (a scaling-error tripwire). Observations
with at least 40\% valid pixels counted towards a minimum of two observations per year; observations below
that fraction contributed their valid pixels to the median stack without counting. For each year,
the per-pixel median over observations gives a yearly summer median. The value of an epoch is the
per-pixel median of its available yearly medians; pixels with fewer than three clear observations in total
over the epoch were masked. All five recent summers produced composites in every unit; in seven units one
baseline summer (two in Nógrád county) failed the two-observation rule and was skipped, so the baseline
median there rests on four (three) summers. The difference map is
\begin{equation}
  \dT(\mathbf{x}) = \mathrm{med}_{2022\text{--}2026}\,\mathrm{LST}(\mathbf{x}) - \mathrm{med}_{2004\text{--}2008}\,\mathrm{LST}(\mathbf{x}).
\end{equation}

\subsection{National mosaic and block sampling}
\label{sec:mosaic}

Because each county run holds data over its whole padded bounding box, neighbouring runs overlap.
Before mosaicking, each county raster was masked to \emph{its own} county boundary, so that the
county pieces are disjoint and overlap pixels cannot be taken from a neighbouring run; the pieces
were then merged into a 240\,m national mosaic, which is used for maps (Fig.~\ref{fig:national}) and
for area statistics (area quantiles, district medians). For every person-weighted statistic, each
census-block centroid was instead sampled at 30\,m from the raster of the county that contains it,
without resampling. Every resident is assigned the $\dT$ of their block centroid; 99.20\% of residents
fall on valid pixels, and the remaining 0.80\% -- including residents of the Ajka--Tapolca coverage
gap -- are excluded from both the numerator and the denominator of every share. The 240\,m mosaic is a
nearest-neighbour sampling of the 30\,m grid.

\subsection{Person-weighted and rank-based statistics}
\label{sec:stats}

Person-weighted quantiles are computed by sorting block values $v_i$ with weights $w_i$ (residents) and
taking the first value at which the cumulative weight share reaches the quantile $q$. The headline
national statistics are \emph{rank based}: we take the $q$-th percentile $t_q$ of $\dT$ over the
240\,m pixels of the national area ($q = 50, 75, 90$) and report the share of residents, and of residents aged
65+, whose block value satisfies $\dT \geq t_q$. If people were spread like land, these shares would be
50\%, 25\% and 10\%. Any spatially uniform additive offset, such as a sensor bias or a hotter set of overpass
days in one epoch, shifts $t_q$ and all block values equally and leaves the shares unchanged. The
documented compositing offsets, however, are county-wise rather than uniform, so uniform-offset
invariance does not by itself cover the national statistic; Section~\ref{sec:national} therefore reports a
sensitivity analysis that perturbs the 20 processing units independently. Two further supports differ
by construction: thresholds are taken on the 240\,m mosaic while block values are sampled at 30\,m, so
the uniform-spread null of 50/25/10\% is approximate; because sampling to 240\,m trims the extreme 30\,m
tails, the mismatch this introduces runs against the reported result (the true null share at the 90th
percentile is slightly above 10\%).

\paragraph{Ten-city own-quarter shares.} For each of the ten largest cities, the threshold is the
75th percentile of $\dT$ over the city's own area (240\,m mosaic pixels inside the city polygon). We report the
share of the city's residents, and of its residents aged 65+, whose block centroid lies in the city and has
$\dT$ at or above that threshold. As a companion statistic, we recompute the quarter over the city's \emph{inhabited} area: the threshold is
the 75th percentile of the city's census-block $\dT$ values (blocks unweighted), so it marks the
fastest-warming quarter of the city's census \emph{blocks} rather than of all land inside the boundary.
Blocks are small where population is dense, so this is a quarter of inhabited places, not of inhabited
area in an areal sense. Because both
thresholds are city-specific, county-wide offsets between
processing units (Section~\ref{sec:limits}) cancel, which a comparison of absolute city medians would not
achieve.

\paragraph{Fifteen-city area and resident medians.} For the 15 most populous cities we compare the
median of $\dT$ over all 30\,m pixels inside the city boundary with the person-weighted median at the
residents' block centroids. Here the city window is read at 30\,m from the city's own county raster, with
neighbouring county rasters used only to fill pixels outside that raster's coverage (which can import
cross-unit offsets at the window edge); city polygons are the
largest OpenStreetMap settlement polygon of each city (Budapest: the administrative boundary used by the
Budapest processing run).

\subsection{Fastest-warming patches}
\label{sec:patches}

Within each of the ten largest cities, the city-masked 30\,m $\dT$ from the city's county raster was
smoothed with a $5\times5$-pixel (150\,m) moving average that ignores missing pixels (cells with fewer
than half of their window valid are discarded). Pixels above the city's 99.5th percentile of the smoothed
field (the top 0.5\% of the city's area) were grouped into 4-connected patches; patches smaller than
20 pixels (1.8\,ha) were discarded and the remaining ones ranked by their peak smoothed $\dT$, keeping at
most 20 per city. This yields 131 patches (156 passed the threshold before the cap) with a total area of
1,116\,ha. Patch peaks quoted below are maxima of the smoothed field; patch means are means of the
unsmoothed $\dT$ over the patch pixels.

\paragraph{Who lives near the patches.} Distances are measured to the nearest patch-\emph{pixel centre}
(up to ${\sim}21$\,m inside the true patch edge): for every
census-block centroid we find the nearest patch-pixel centre and count residents within 250\,m and 500\,m.
The 500\,m count depends on how the patch outline is drawn; an independent recomputation with a
different patch definition gave a lower value, and we report the range of the two.

\paragraph{Sentinel-2 checks.} For each patch, two growing-season epochs (April~2017--September~2018 and
April~2025--September~2026) of Sentinel-2 L2A scenes were summarised as per-pixel epoch medians of NDVI,
NDWI and NDBI and the scene-to-scene NDVI standard deviation on a 20\,m grid in a 600\,m window around
the patch centroid. Rule-based thresholds on changed-pixel fractions assign an automatic label
(water loss, construction, vegetation loss, built before 2017, greening, mixed). Sentinel-2 starts in
2015, so this window is shorter than the 2004--2008 baseline. The leading patches were also inspected
as least-cloudy summer true-colour pairs (2017 and 2026) and on 2014 very-high-resolution imagery.

\subsection{Within-block canopy--built contrast}
\label{sec:canopy}

For each of the ten cities we took the recent-epoch (2022--2026) summer median LST at 30\,m inside the
city boundary and the fractions of WorldCover tree (class 10) and built-up (class 50) cover within each
30\,m pixel (10\,m classes averaged onto the 30\,m grid). The city raster was tiled into non-overlapping
blocks of $33\times33$ pixels (${\sim}1$\,km$^2$). A pixel is tree-dominant if its tree fraction is at
least 0.6 and built-dominant if its built-up fraction is at least 0.6; a block is retained if it contains at least 15 pixels of
each kind. The block statistic is the median LST of its built-dominant pixels minus the median LST of
its tree-dominant pixels. Pairing within blocks removes most of the confounding by location (canopy
tends to sit on hills, along rivers and at the urban edge). Two selection effects remain: WorldCover is
a 2021 snapshot while the LST epoch runs to 2026, so cover change within the epoch contaminates the
classes in one direction; and the retention rule keeps only blocks that mix substantial tree and
built cover, a selected subset of block types (53--513 blocks per city). We report the median over blocks per city
and, as a sensitivity check, the pooled median across dominance thresholds 0.5--0.8 and minimum pixel
counts 10--25 per class.

\section{Results}
\label{sec:results}

\subsection{National: warming is concentrated where few people live}

\begin{figure}[t]
  \centering
  \includegraphics[width=\textwidth]{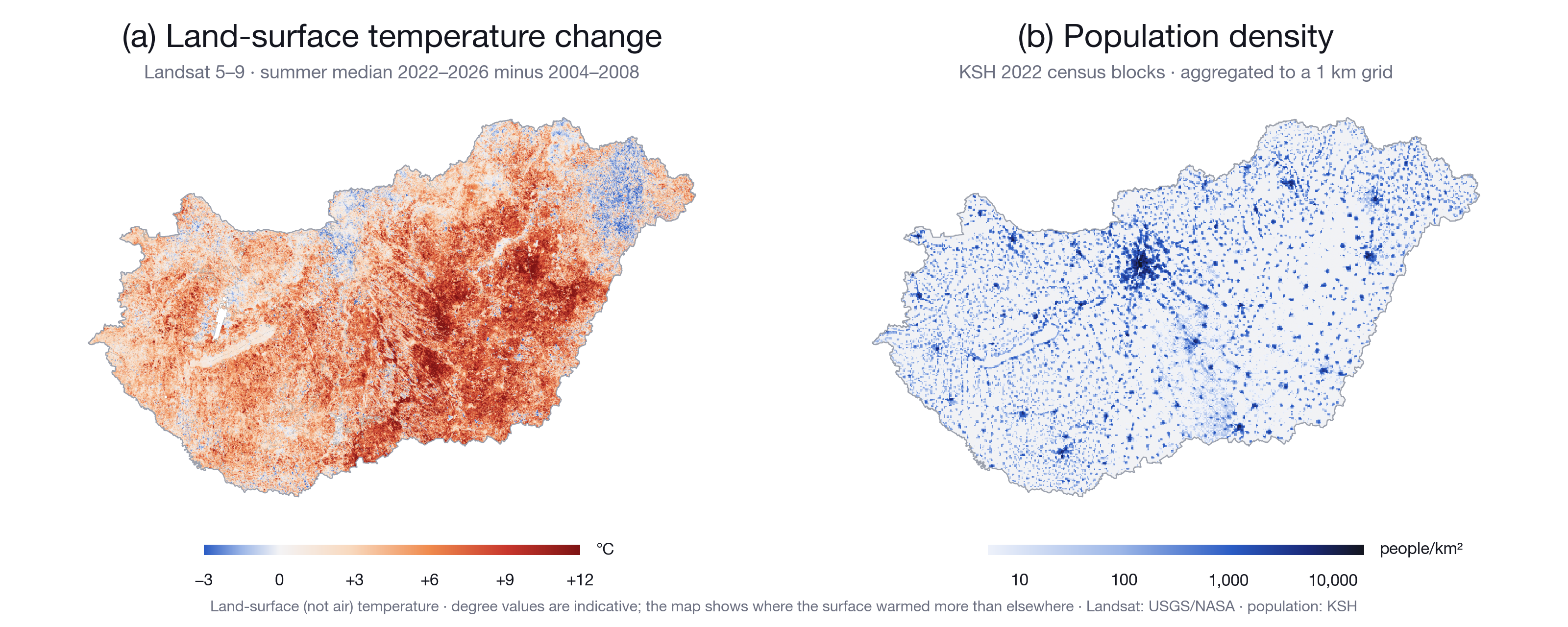}
  \caption{(a) Summer land-surface temperature change, median 2022--2026 minus median 2004--2008
  (Landsat 5--9, own-county-masked 240\,m mosaic). Degree values are indicative (Section~\ref{sec:limits}).
  The white slit in the west is the Landsat coverage gap in the Ajka and Tapolca districts.
  (b) 2022 census population (KSH), census-block counts summed on a 1\,km grid.}
  \label{fig:national}
\end{figure}

Figure~\ref{fig:national} shows the national difference map next to population density. The
largest increases appear on the sparsely populated arable land of the Great Hungarian Plain, where
summer surface temperature also depends on sowing, harvest timing and drought. Assigning each resident
the change at their block centroid gives a person-weighted median $\dT$ of 2.57\degC{}, against an
area median of 3.98\degC{}: the surroundings of residents warmed by about 1.4\degC{} less than the
country's surface.

\begin{figure}[t]
  \centering
  \includegraphics[width=0.7\textwidth]{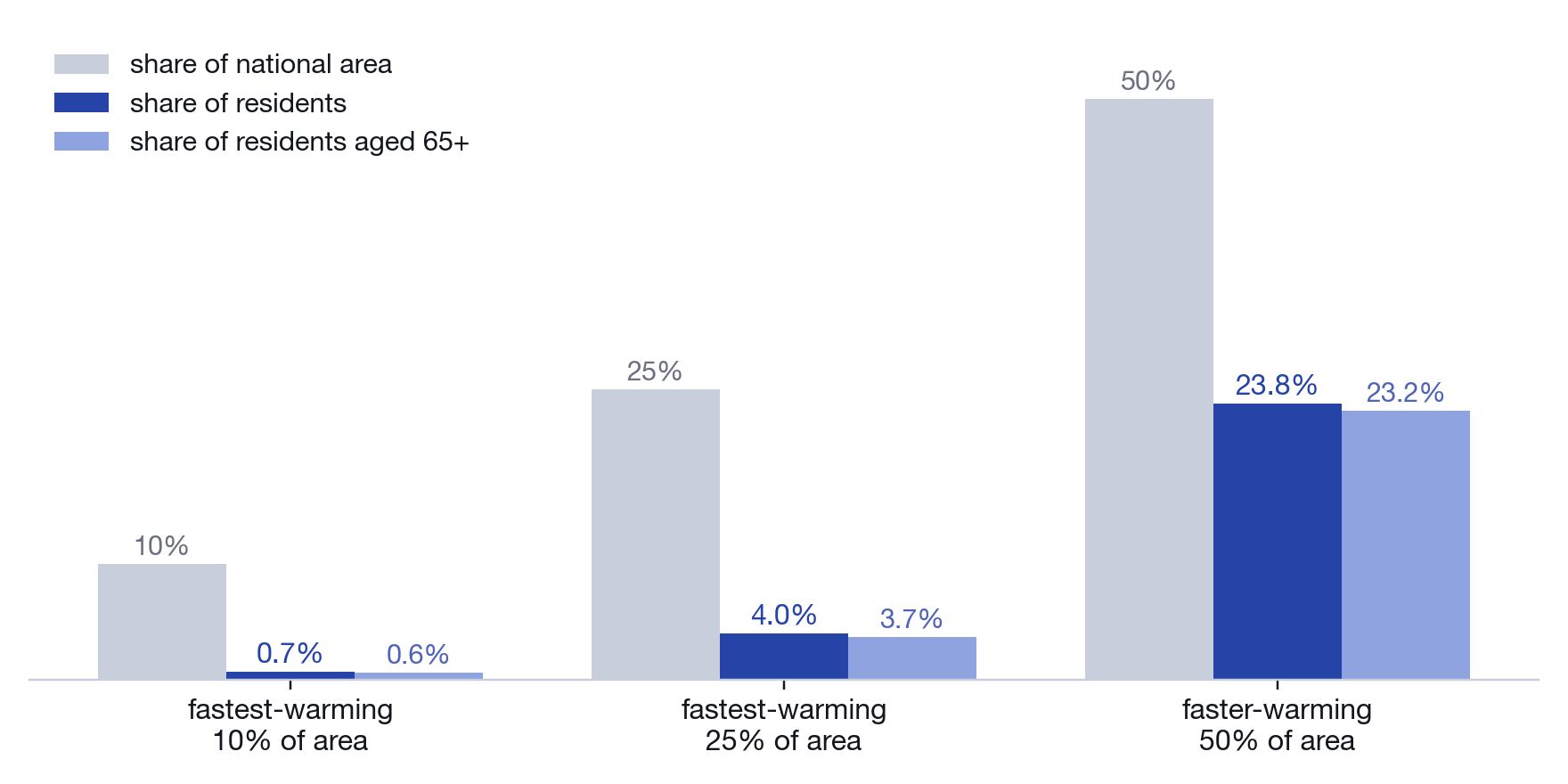}
  \caption{Share of the national area, of residents and of residents aged 65+ in the fastest-warming
  10\% and 25\% and the faster-warming 50\% of Hungary's area. Thresholds are area percentiles of $\dT$,
  so the comparison is invariant to uniform offsets. Population: KSH 2022 census blocks.}
  \label{fig:areapop}
\end{figure}

The rank-based comparison (Fig.~\ref{fig:areapop}) is independent of the absolute calibration. The
fastest-warming 10\% of the national area ($\dT \geq 9.1$\degC{} in this realisation) holds 0.7\% of
residents; the fastest-warming quarter ($\dT \geq 6.6$\degC{}) holds 4.0\%; the faster-warming half
($\dT \geq 4.0$\degC{}, the area median of 3.98\degC{} rounded) holds 23.8\%. Under a uniform distribution these shares would be 10, 25 and
50\%. Residents aged 65+ follow the same pattern with slightly lower shares (0.6\%, 3.7\%, 23.2\%).
\label{sec:national}%
Because the 20 processing units carry county-wide offsets of up to $\pm0.75$\degC{}
(Section~\ref{sec:limits}), we perturbed each unit by an independent offset drawn uniformly in
$\pm0.75$\degC{} (500 draws) and recomputed the three shares, adding two adversarial signed
combinations (all ten city-holding units shifted one way, the rest the other). The resident shares stay
within 0.6--0.8\% (top tenth), 3.7--4.6\% (top quarter) and 22.0--27.5\% (top half): the mismatch
survives county-level calibration error.

The gap between area and residents is visible at district level. In the Kecskemét district the area
median is $+5.5$\degC{} and the residents' median $+3.0$\degC{}; in the Cegléd district $+8.2$ and
$+4.2$\degC{}. Differences between districts smaller than about 1\degC{} are within the
compositing noise (Section~\ref{sec:limits}).

\subsection{Within cities: residents live in the cooler-trending part of their city}

\begin{figure}[t]
  \centering
  \includegraphics[width=0.68\textwidth]{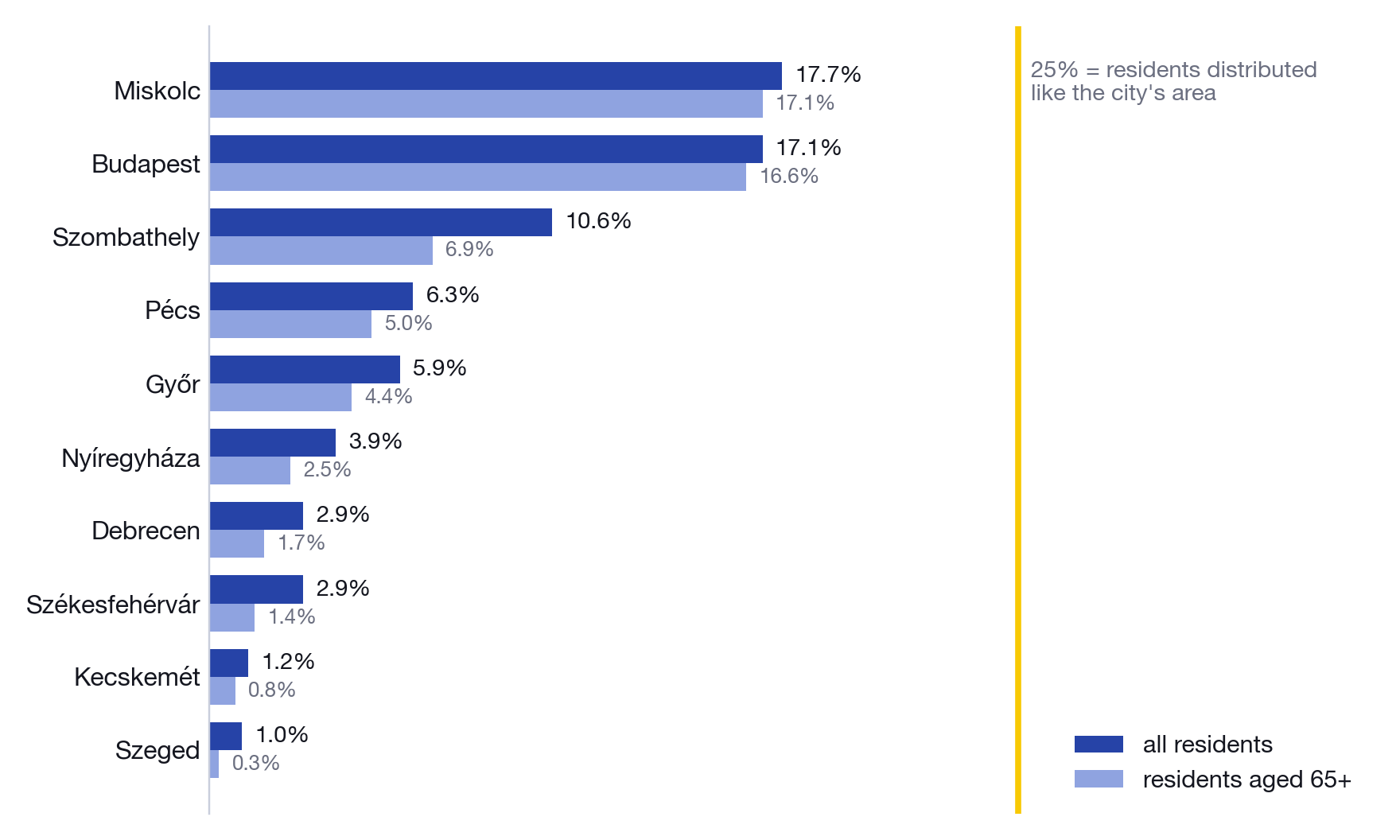}
  \caption{Share of all residents and of residents aged 65+ living in their city's own fastest-warming
  quarter by area, for the ten largest Hungarian cities. The vertical line marks 25\%.}
  \label{fig:tencities}
\end{figure}

Farmland could explain the national result on its own, so we repeat the comparison inside each of the
ten largest cities against the city's own fastest-warming quarter by area (Table~\ref{tab:quarter},
Fig.~\ref{fig:tencities}). In all ten cities fewer than 25\% of residents live there: 17--18\% in Miskolc
and Budapest, 11\% in Szombathely, 6\% in Pécs and Győr, 4\% in Nyíregyháza, 3\% in Székesfehérvár and
Debrecen, and 1\% in Kecskemét and Szeged. The share of residents aged 65+ is lower than the all-age share in every
city, by 0.4--3.7 percentage points; the smallest gaps (Kecskem\'et, Budapest, Miskolc, Szeged, all
under one point) are within noise. In absolute terms, the Budapest quarter is still home to about 286 thousand people.
Recomputed over the census blocks, the shares move much closer to an even spread
(14.0--25.5\%; Table~\ref{tab:quarter}), with Budapest and Sz\'ekesfeh\'erv\'ar at or marginally above
parity (25.5\%). This is consistent with much of the whole-area signal reflecting uninhabited land
inside the administrative boundary, though part of the convergence is mechanical: a person-weighted
share evaluated against a block-quantile threshold tends toward 25\% whenever block population is only
weakly related to $\dT$. In the blocks variant, the shares of residents aged 65+ are again lower than
the all-age shares in every city (12.1--24.8\%; \texttt{ksh\_cities\_quarter\_blocks.csv}).

\begin{table}[t]
  \centering
  \small
  \caption{Residents in each city's own fastest-warming quarter (threshold: 75th percentile of
  $\dT$ over the city's whole area, or over its census-block values -- the inhabited area). 25\% would
  mean residents are distributed like the respective reference area. The 65+ column refers to the
  whole-area quarter; the blocks-variant 65+ shares are in the source file.
  Source: \texttt{ksh\_cities\_quarter.csv}, \texttt{ksh\_cities\_quarter\_blocks.csv}.}
  \label{tab:quarter}
  \begin{tabular}{lrrrrr}
    \toprule
    City & Residents & Share of & Share, inhabited & Share of & Residents \\
         & (KSH)     & residents (\%) & blocks (\%) & 65+ (\%) & in quarter \\
    \midrule
    Miskolc        &   147,533 & 17.7 & 21.8 & 17.1 &  26,050 \\
    Budapest       & 1,685,342 & 17.1 & 25.5 & 16.6 & 285,971 \\
    Szombathely    &    78,188 & 10.6 & 22.3 &  6.9 &   8,232 \\
    Pécs           &   139,330 &  6.3 & 19.9 &  5.0 &   8,740 \\
    Győr           &   127,599 &  5.9 & 23.6 &  4.4 &   7,549 \\
    Nyíregyháza    &   116,293 &  3.9 & 17.9 &  2.5 &   4,555 \\
    Székesfehérvár &    95,045 &  2.9 & 25.5 &  1.4 &   2,668 \\
    Debrecen       &   199,858 &  2.9 & 23.0 &  1.7 &   5,885 \\
    Kecskemét      &   108,120 &  1.2 & 14.0 &  0.8 &   1,295 \\
    Szeged         &   158,793 &  1.0 & 16.3 &  0.3 &   1,569 \\
    \bottomrule
  \end{tabular}
\end{table}

The level of these shares depends partly on how much unbuilt land the city boundary encloses, so the
ranking of cities should be read with caution; the consistent pattern across all ten cities is the
robust result. Ranking cities by absolute medians gives a different order (Szeged, for example, then
appears among the most affected), which largely reflects county-wide offsets between processing units;
the own-quarter statistic removes them.

\begin{figure}[t]
  \centering
  \includegraphics[width=0.86\textwidth]{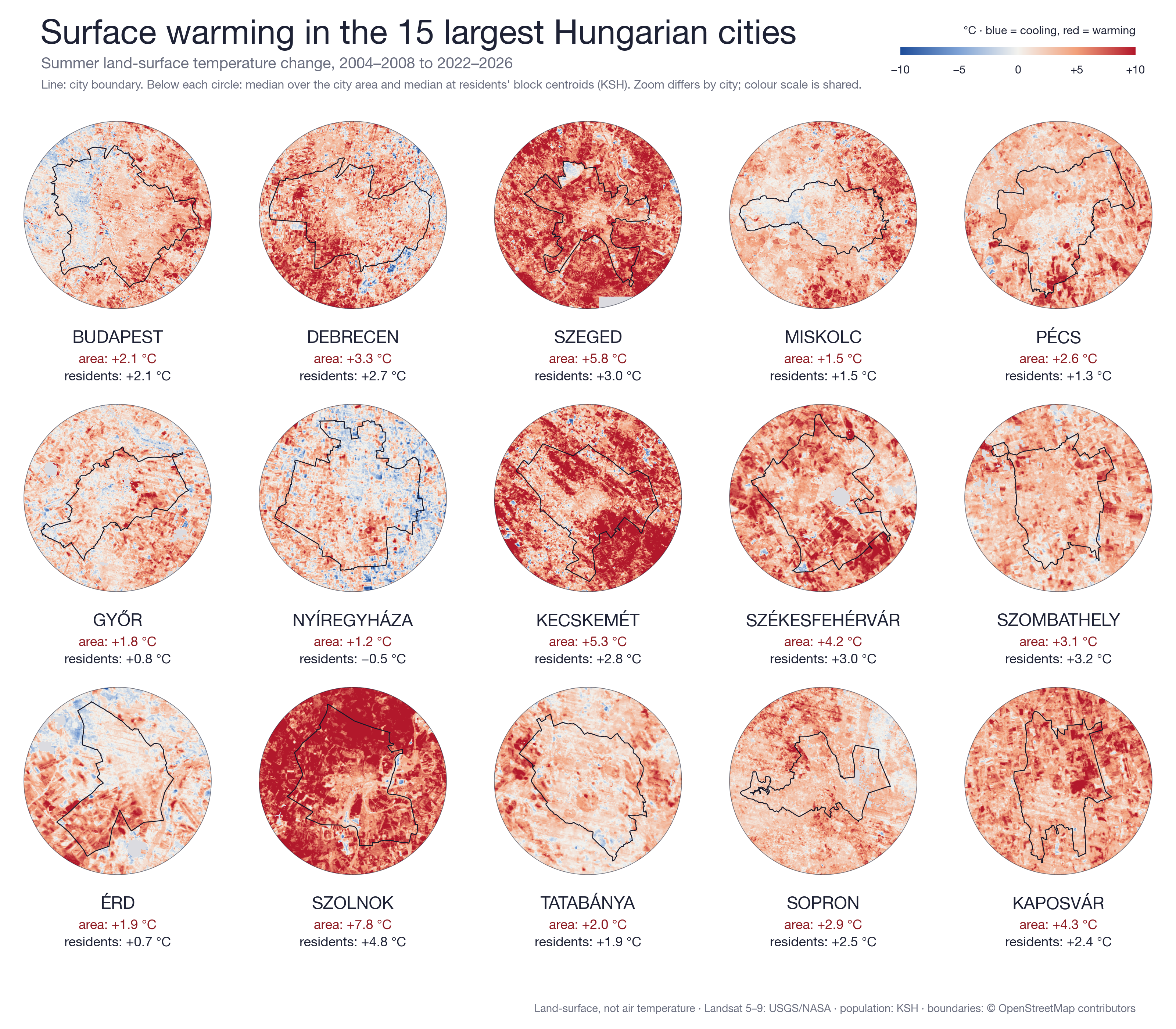}
  \caption{Summer LST change around the 15 most populous Hungarian cities (shared $\pm10$\degC{} scale;
  zoom differs by city). Black line: city boundary. Below each circle: median $\dT$ over the city area
  and person-weighted median at residents' census-block centroids. Absolute values carry the
  county-level offsets discussed in Section~\ref{sec:limits}; compare the two numbers within a city.}
  \label{fig:cities15}
\end{figure}

Figure~\ref{fig:cities15} extends the view to the 15 most populous cities. (In Nyíregyháza the
residents' median is slightly negative, $-0.5$\degC{}, within the compositing noise.) In several cities the
strongest warming lies at the edge of the administrative area on unbuilt land, while the inhabited core
is lighter, so area and resident medians diverge: Szeged $+5.8$ vs $+3.0$\degC{}, Szolnok $+7.8$ vs
$+4.8$\degC{}, Kecskemét $+5.3$ vs $+2.8$\degC{}. In four cities (Budapest, Miskolc, Tatabánya and
Szombathely) the two medians are practically equal.

\subsection{The fastest-warming patches and who lives near them}

The 131 patches (Section~\ref{sec:patches}) have smoothed peak changes between $+9.7$ and $+25.7$\degC{}.
Within 500\,m of the nearest patch pixel live 13--23 thousand residents, 0.5--0.8\% of the 2.86 million residents of
the ten cities; the range reflects the patch definition. Within 250\,m live about 3,500. The most extreme
patches are predominantly uninhabited peripheral industrial sites and outer agricultural land.

\begin{figure}[t]
  \centering
  \includegraphics[width=0.72\textwidth]{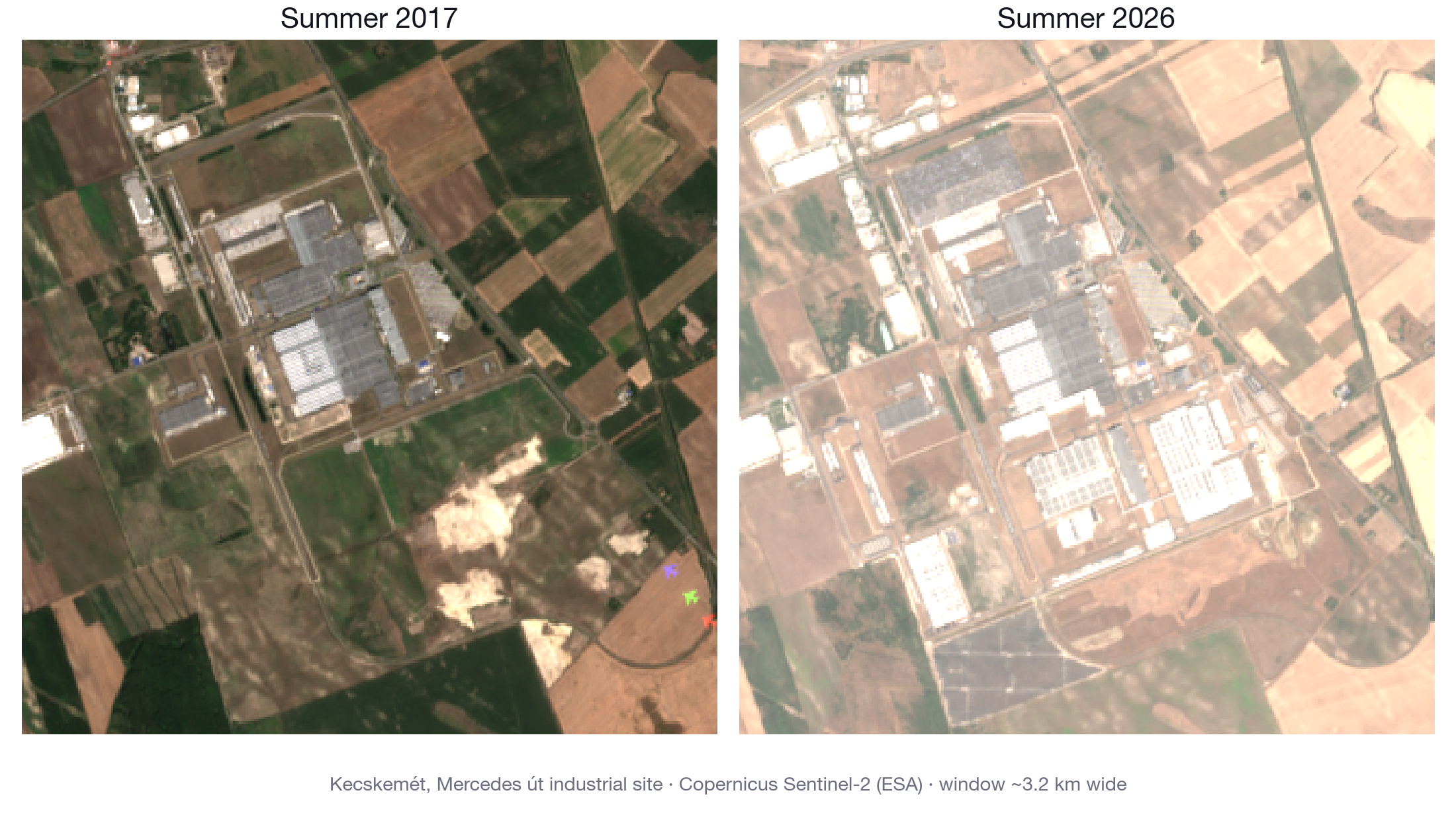}
  \caption{The Mercedes út industrial site in Kecskemét, the fastest-warming patch among the ten
  cities, in least-cloudy summer Sentinel-2 true-colour scenes of 2017 and 2026 (window ${\sim}3.2$\,km wide).
  Contains modified Copernicus Sentinel data.}
  \label{fig:kecskemet}
\end{figure}

The leading patch is the Mercedes út industrial site in Kecskemét: a 101\,ha patch with a mean change
of $+19$\degC{} and $+26$\degC{} at its strongest point. On 2014 very-high-resolution imagery the first
plant already stands, with arable fields on its southern side; by 2026 these are covered by halls and
paved surfaces (Fig.~\ref{fig:kecskemet}). Construction of the first plant began in 2008, with production from 2012, so the site was essentially
unbuilt during the 2004--2008 baseline and the change includes both phases of development. In Győr, a 34\,ha patch along Audi Hungária út
warmed by a mean of $+15$\degC{}; it was already a construction site on 2014 imagery, i.e.\ it was built
before the Sentinel-2 record. In Pécs, the 2.5\,ha leading patch ($+15$\degC{} smoothed peak) is a former
open-pit lake: dark open water is visible in 2014 and has disappeared by 2026.

Automatic Sentinel-2 labels proved weak: an independent 12-patch spot check found roughly half to
two-thirds of them correct, chiefly because the summer appearance of arable land depends on sowing,
harvest timing and drought. We therefore discuss only individually verified cases, and the labels are
indicative. The 131 patches describe the extremes of ten cities, not a representative national sample.

\subsection{Mature canopy is cooler than built surface within the same block}

\begin{figure}[t]
  \centering
  \includegraphics[width=0.7\textwidth]{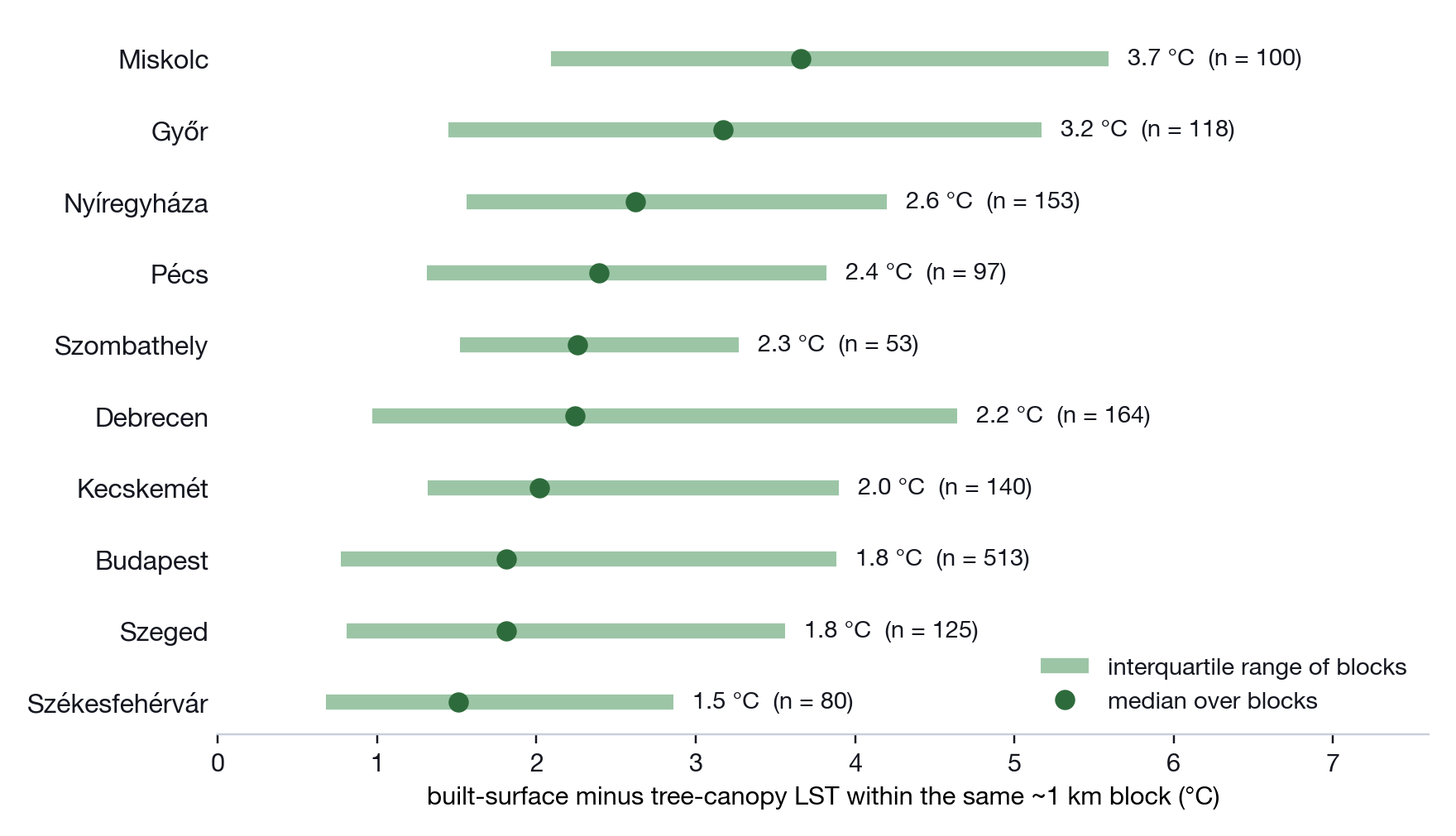}
  \caption{Within-block surface temperature contrast between built-dominant and tree-dominant 30\,m
  pixels (ESA WorldCover 2021, dominance $\geq 0.6$, $\geq15$ pixels of each per block), 2022--2026 summer
  median LST. Dots: median over blocks; bars: interquartile range; $n$: number of blocks.
  Source: \texttt{canopy\_cooling.csv}.}
  \label{fig:canopy}
\end{figure}

Across 1,543 blocks in the ten cities, tree-dominant pixels are about 2\degC{} cooler at the surface than
built-dominant pixels in the same ${\sim}1$\,km$^2$ block (pooled median 2.15\degC{}, interquartile range 1.08--4.16\degC{}, at the baseline
thresholds; 1.9--2.6\degC{} across the twelve threshold combinations, with stricter dominance giving larger gaps). City medians range from 1.5\degC{} (Székesfehérvár) to 3.7\degC{} (Miskolc;
Fig.~\ref{fig:canopy}). In hilly Miskolc, trees may stand on higher slopes, so terrain is not fully
controlled there. These are surface, not air, temperatures, and they refer to existing mature canopy.

\section{Discussion}
\label{sec:discussion}

The central result is a mismatch: in Hungary, the surface warmed most between 2004--2008 and
2022--2026 where the fewest people live, nationally and within each of the ten largest cities. Because
it rests on area percentiles rather than degree values, this result does not depend on the absolute
calibration of the difference map. It is consistent with the strong control of summer LST by vegetation
state \citep{imhoff2010,chakraborty2019simplified}: on arable land, crop phenology, harvest timing and
drought on the composited overpass days strongly affect summer surface temperature, and the most extreme
urban patches are mostly greenfield industrial sites and farmland at the city edge.

A change map is therefore not a targeting map. It shows where conditions changed most, not where they
are worst today, nor for whom. Studies of heat disparities rely on present-day heat layers
\citep{hsu2021,benz2021,chakraborty2019erl}, and heat-related health risk depends strongly on age
\citep{kovats2008,ballester2023}. A layer suitable for prioritising interventions, which we leave to future
work and do not compute here, would combine (i) present-day summer heat load, (ii) the age structure of
the resident population at census-block resolution, and (iii) the existing canopy, identifying where
many older people live in hot blocks with little tree cover. The census-block data used here would allow
such a layer to be built and published as district- and city-level aggregates.

The canopy result, finally, points to one lever such a layer would weigh. The within-block contrast of about
2\degC{} is in line with the cooling associated with urban tree cover in empirical studies
\citep{bowler2010,ziter2019}. It applies to mature canopy; newly planted trees provide little shade for
years, and the corresponding air-temperature difference is smaller than the surface difference.

\section{Limitations}
\label{sec:limits}

\paragraph{Surface versus air temperature.} LST is a radiative skin temperature at the Landsat
overpass time (mid-morning). It is not the air temperature people experience, and the two diverge most
over dry bare soil and dark roofs \citep{voogt2003,stewart2012,venter2021}.

\paragraph{Sensor change.} The baseline relies on Landsat~5 TM and Landsat~7 ETM+, the recent epoch on
Landsat~8 and~9 TIRS. Retrieval differences between sensors \citep{cook2014,malakar2018} enter the
absolute $\dT$; rank-based shares remove them only to the extent that they are spatially uniform, and
two mechanisms make them partly land-cover-correlated. The mid-morning overpass differs by tens of
minutes between the epochs, and morning surface heating is fastest over dry bare and arable land and
slowest over water and dense canopy, which inflates the recent epoch over exactly the surfaces where
the strongest $\dT$ is found. Single-channel retrieval error also varies by surface type. We did not
quantify the inter-epoch offset; a check on pseudo-invariant surfaces (large water bodies, dense forest
interiors) is the natural next step. The baseline is additionally affected by ETM+ SLC-off striping:
gaps are treated as missing data, so the baseline's effective number of observations varies
pixel-to-pixel in a striped pattern; we did not test $\dT$ for stripe-aligned structure.

\paragraph{Clear-sky sampling and summer-to-summer variance.} Each epoch is a median over the clear-sky
overpasses of (up to) five summers. Single-summer medians differ strongly: the median across the 20 units' county-median LST was
29.6\degC{} in 2023 and 40.1\degC{} in 2026, a spread of about 10\degC{} (2026 was the hottest of the
five recent summers in 16 of the 20 units, 2023 the coolest in all 20). The national absolute change is therefore
not reliable; spatial contrasts and area-versus-population comparisons are.

\paragraph{County compositing offsets.} The 20 units were composited independently. Where they overlap,
the same pixel differs by 0.5--1.4\degC{} between runs, with county-wide offsets of up to $\pm0.75$\degC{}.
We therefore quote contrasts and within-unit ranks rather than absolute cross-county comparisons, and treat
district differences below about 1\degC{} as noise. The national rank-based shares do compare ranks
across units; the perturbation analysis in Section~\ref{sec:national} bounds the resulting error
(top-tenth share 0.6--0.8\%, top-quarter 3.7--4.6\%, top-half 22.0--27.5\%).

\paragraph{Coverage gap.} Gaps in the Landsat scene inventory leave the Ajka district (60.9\% of pixels
covered) and the Tapolca district (90.3\%) incomplete; they appear as a slit in the maps (white in Fig.~\ref{fig:national}).

\paragraph{Patch magnitudes.} The extreme patches are, by selection, places where the surface changed
category (fields to metal roofs, open water to dry pit). There the Collection~2 emissivity
prescription, compiled largely from 2000s observations, can be wrong for the recent epoch, adding
retrieval error of possibly several degrees and unknown sign to patch-level $\dT$; patch means and
peaks are therefore indicative, not calibrated magnitudes.

\paragraph{Label accuracy.} Automatic cause labels for the patches are indicative only (roughly half to
two-thirds correct in a 12-patch spot check), and the Sentinel-2 window (2017--2026) is shorter than the
warming window.

\paragraph{City boundaries.} All city-level statistics depend on the administrative boundary, in
particular on how much farmland and unbuilt land it encloses. This affects the level of the own-quarter
shares and the area medians, and hence the ordering of cities.

\paragraph{Ecological inference.} Each resident is assigned the 30\,m value at the centroid of their census
block. Blocks contain a mix of surfaces, and residents spend time elsewhere; results describe the
distribution of residential locations over the warming field, not individual exposure
\citep{robinson1950}. Results may also change with the spatial unit of aggregation \citep{openshaw1984}.

\paragraph{Canopy contrast.} The recent epoch's thermal band is acquired at 100\,m native resolution
and distributed at 30\,m, which mixes tree and built signals and likely leads to an underestimate of the
contrast; the mid-morning acquisition also precedes the daily maximum of the canopy--built surface
contrast. Terrain is not explicitly controlled.

\section{Data and code availability}
\label{sec:availability}

An interactive map of the difference field with district-level statistics (area median and upper decile,
residents' median, population and share aged 65+) and the leading patches is available at
\url{https://milanjanosov.github.io/hungary-warming-map/} (source:
\url{https://github.com/milanjanosov/hungary-warming-map}). Analysis code, figure scripts and aggregated
district- and city-level tables are archived on Zenodo (DOI: 10.5281/zenodo.25244250). The KSH census-block
data are not redistributable; only district- and city-level aggregates derived from them are published.
Landsat, Sentinel-2 and WorldCover data are openly available from their providers.

\section*{Acknowledgements}
Landsat Collection~2 data courtesy of the U.S. Geological Survey and NASA. Contains modified Copernicus
Sentinel data (2017--2026), processed by ESA. ESA WorldCover 2021 \copyright{} ESA WorldCover project,
contains modified Copernicus Sentinel data. Census-block population data: Hungarian Central Statistical
Office (KSH); the analysis and its interpretation are the author's own. Boundaries \copyright{}
OpenStreetMap contributors. Data access via Microsoft Planetary Computer.

\bibliographystyle{plainnat}
\bibliography{refs}

\end{document}